\documentclass[aps,prl,reprint,longbibliography,superscriptaddress]{revtex4-2}
\usepackage{amsmath,amssymb,booktabs}
\usepackage{graphicx}
\usepackage[colorlinks=true,allcolors=blue]{hyperref}
\newcommand{\EndMatterRef}{%
  \begingroup
  \hypersetup{linkcolor=black}%
  \hyperref[sec:end-matter]{End Matter}%
  \endgroup
}
\begin{document}
\title{Finite-Temperature Gauge-Field Sampling from Zero-Temperature Configurations}

\author{Jian Liang} %
\email{jianliang@scnu.edu.cn}
\affiliation{State Key Laboratory of Nuclear Physics and Technology, Institute of Quantum Matter, South China Normal University, Guangzhou 510006, China}
\affiliation{Guangdong Basic Research Center of Excellence for Structure and Fundamental Interactions of Matter, Guangdong Provincial Key Laboratory of Nuclear Science, Guangzhou 510006, China}

\author{Long-cheng Gui} %
\email{guilongcheng@hunnu.edu.cn}
\affiliation{Department of Physics, Hunan Normal University,  Changsha 410081, China }
\affiliation{Synergetic Innovation
Center for Quantum Effects and Applications (SICQEA), Changsha 410081, China}
\affiliation{Key Laboratory of Low-Dimensional Quantum Structures and Quantum Control of Ministry of Education, Changsha 410081, China}

\author{Jun Shi} %
\email{junshi@gdut.edu.cn}
\affiliation{Guangdong Provincial Key Laboratory of Sensing Physics and System Integration Applications, 
School of Physics and Optoelectronic Engineering, Guangdong University of Technology, Guangzhou, Guangdong 510006, China}

\begin{abstract}
We propose a novel approach to obtain gauge configurations at several
finite temperatures from a single zero-temperature ensemble. We split
the original lattice along the time direction into two shorter lattices,
each periodic in time, and vary the split to obtain different pairs of
temperatures. We develop a gauge-equivariant normalizing flow that
combines staples computed separately on the original and split lattices
to move the split configurations toward their target distributions.
In $2+1$-dimensional $\mathrm{SU}(2)$ gauge theory, we train a flow for
an even split at $\beta=2$ and adapt it to other split ratios, temporal
extents, and spatial volumes, as well as to $\beta=3$. We report the
effective sample sizes, which indicate good overlap between the flowed
and target distributions. We further compute the partition-function
ratio and measure Polyakov-loop correlations and distributions, confirming
that the split lattices exhibit the expected finite-temperature behavior.
We also demonstrate the computational advantage of our approach over
other methods. Our approach could potentially reshape the sampling
procedure for finite-temperature lattice studies.
\end{abstract}
\maketitle

\textit{Introduction.---}
Finite-temperature lattice gauge theory provides a first-principles way
to study the thermodynamics and phase structures of strongly
interacting QCD matter. A temperature scan typically requires
generating a separate equilibrium gauge ensemble at each temperature.
We propose a novel idea for reusing a single ensemble of
zero-temperature gauge configurations in calculations at several finite
temperatures. This allows the cost of generating the input ensemble
to be shared across the temperature scan.

At fixed lattice spacing, a shorter Euclidean time extent corresponds
to a higher temperature. We therefore split the periodic time direction
of the original lattice into two shorter segments, each with its own
periodic boundary condition. Varying the split gives different pairs of
target temperatures from the same input gauge configurations. The split
changes the link connections and hence the plaquettes at the cuts,
giving the split lattices a different action and equilibrium
distribution. Building on existing gauge-equivariant normalizing flows,
we develop a flow for temporal splitting whose link updates use the
connections on both the original and split lattices. The resulting flow
moves the distribution of the split configurations toward the target
distribution. Reweighting corrects the remaining mismatch and allows
us to measure observables in the target ensembles without bias.

Normalizing flows have been used to sample lattice field
theories~\cite{Albergo2019}, with gauge-equivariant constructions for
Abelian and non-Abelian gauge fields~\cite{Kanwar2020,Boyda2021,Abbott2023}.
In two-dimensional $\mathrm{U}(1)$ gauge theory, flows have provided an
alternative to heat-bath sampling by generating configurations from
a Haar-uniform prior separately at each temporal extent~\cite{KirwanRyan2024}.
Flows have also been used to transport existing equilibrium ensembles
between actions with different gauge couplings or external
sources~\cite{Abbott2024,AbbottGenerating2026}. Localized flows have
improved topological sampling in gauge theories with open-boundary
defects~\cite{AbbottDefect2024,Bonanno2026}. In scalar $\phi^4$ theory, a
localized flow changes how replicas are sewn together to estimate R\'enyi
entanglement entropies~\cite{Bulgarelli2025}. In our case, splitting changes how gauge
rotations act on the links at the cuts. We therefore modify the flow to
preserve equivariance under the rotations that act identically on both
geometries.

Using this flow in $2+1$-dimensional $\mathrm{SU}(2)$ gauge theory, we
train a base model and adapt it to different temporal extents and split
ratios. At $L=4$ and $\beta=2$, the effective sample size after reweighting
is $47\%$--$59\%$ of the input sample size across all 25 splits, showing
that the flow can effectively transport configurations from the original
distribution toward the target distributions at higher temperatures.
To verify the finite-temperature behavior of the split lattices, we
estimate the change in dimensionless free energy using the
partition-function ratio obtained by flow reweighting~\cite{Nicoli2021}.
We also measure Polyakov-loop correlations and distributions. This
free-energy difference becomes more pronounced as the shorter lattice
gets hotter, accompanied by slower decay of the Polyakov-loop correlations
and changes in the Polyakov-loop distribution. In our benchmarks, flow
reweighting is more computationally efficient than both nonequilibrium
Monte Carlo and the Bennett acceptance ratio method for estimating the
partition-function ratio. Given these efficiency gains, extending the
method to higher space-time dimensions and to $\mathrm{SU}(3)$ gauge
fields would potentially allow a single zero-temperature ensemble to
serve as input for lattice QCD temperature scans at fixed lattice spacing.
The cost of generating that ensemble would then be shared across the
temperatures studied.

\textit{Temporal splitting and gauge-equivariant normalizing flow.---}
We split the temporal circle of a periodic $L^2\times N$ lattice into
two segments of lengths $n$ and $N-n$, each periodic in time, with
temporal links $n-1\to0$ and $N-1\to n$ closing the two segments at
each spatial site.
We use the Wilson action $S=-\frac{\beta}{2}\sum_p\operatorname{ReTr}U_p$,
where $U_p$ is the plaquette matrix.
The target action separates into the sum of two Wilson actions, one for
each segment. The corresponding temperatures are $1/(an)$ and
$1/[a(N-n)]$. Choosing different cuts defines several target measures
for the same ensemble.
For a fixed split, we extend the staple-based gauge-equivariant
flow of Ref.~\cite{Abbott2024} to map an original configuration $U$
invertibly to a pair of split configurations $V=f_\theta(U)$, where
$\theta$ denotes the trainable parameters. A graph network mixes staples
from both geometries, and geometric weights focus updates near the cuts.

For any set $E$ of input configurations, invertibility makes $U\in E$
and $V\in f_\theta(E)$ the same event, so they have the same probability.
The Jacobian accounts for the local change in volume, keeping the flowed
density normalized. One forward pass and evaluation of its Jacobian then
suffice to compute the reweighting factor from the original and target
actions.
Gauge transformations leave the physics unchanged. We therefore require
\begin{equation}
 f_\theta(gU)=g f_\theta(U)
 \label{eq:common-equivariance}
\end{equation}
for gauge transformations $g$. A gauge transformation can leave the split
links unchanged while changing the original links. Equivariance under
such a transformation would map distinct inputs to the same output.
We therefore restrict $g$ to gauge rotations that act identically on the
links before and after the split. Since the two temporal links at the cuts
exchange their destinations at $t=0$ and $t=n$, this requires
$\Omega(\mathbf{x},0)=\Omega(\mathbf{x},n)$, where $\Omega(\mathbf{x},t)$
is the gauge rotation at site $(\mathbf{x},t)$.

The normalizing flow is implemented as a neural network with $K$
successive coupling layers, $f_\theta=f_K\circ\cdots\circ f_1$.
Each layer keeps the frozen links $U_f$ fixed and uses them to
determine how the active links $U_a$ are updated:
\begin{equation}
 f_k(U_f,U_a)
   =\bigl(U_f,\,\phi_k(U_a;U_f)\bigr).
\end{equation}
For fixed $U_f$, the update $\phi_k$ is invertible in $U_a$.
This split simplifies the Jacobian determinant. The active set varies
across layers so that every link can be updated. To construct $\phi_k$,
we set the active link matrices to zero in a copy of the input field,
giving $\bar U=(U_f,0)$. We use $\bar U$ to construct sixteen staple
matrices $B_{\ell i}$ for each active link from the original and split
geometries.

For each active link $\ell$, we mix the staples from the two
geometries and apply the geometric weight $d_\ell$,
\begin{equation}
 \widetilde B_{\ell i}
 =d_\ell\left(B_{\ell i}+\sum_j M_{\ell ij}B_{\ell j}\right).
 \label{eq:weighted-staple-mixing}
\end{equation}
From the active link $U_\ell$ and its mixed staples, we construct a
traceless anti-Hermitian generator and rescale it to obtain $A_\ell$
so that the link update is invertible. The update is
\begin{equation}
 [\phi_k(U_a;U_f)]_\ell=e^{A_\ell}U_\ell.
 \label{eq:link-update}
\end{equation}
Under $g$, $A_\ell(gU)=\Omega(x)A_\ell(U)\Omega^\dagger(x)$.
Therefore, the updated link follows the same gauge transformation rule
as $U_\ell$.

The fixed weights $d_\ell$ give greater weight to staples near the cuts.
The residual flow of Ref.~\cite{Abbott2024} uses the convolved staples
directly, corresponding to $M_{\ell ij}=0$. Trainable combinations of
staples within a single lattice geometry have been used to construct
active loops~\cite{AbbottStaples2025}. We use a graph network to compute
configuration-dependent coefficients $M_{\ell ij}$ that mix staples
from the original and split geometries. This significantly improves
reweighting efficiency. Details of the staple construction, link
generator, geometric weights, and graph network are given in the
\EndMatterRef.

Each coupling layer uses the same trainable parameters for all its active
links. These parameters can therefore be reused when the spatial size,
temporal extent, or split ratio changes, with the active links and their
neighborhoods defined on the new geometry.

\textit{Training, transfer, and statistical performance.---}
We train the flow by minimizing the reverse Kullback--Leibler (KL)
divergence from the flowed density $\rho_\theta$ to the target density
$p_t$. The change of variables gives
$\rho_\theta(V)=p_s(U)/\mathcal J_\theta(U)$, where $p_s$ is the input
density and $\mathcal J_\theta(U)$ is the absolute Jacobian determinant
of the flow at $U$. Up to a constant, the loss is
$-\langle \log w_\theta(U)\rangle_s$, where the average is over the
original ensemble and the unnormalized weight is given by
\begin{equation}
 \log w_\theta(U)
   =S_s(U)-S_t(f_\theta(U))+\log\mathcal J_\theta(U),
 \label{eq:transport-weight}
\end{equation}
Here $S_s$ and $S_t$ are the Wilson actions before and after the split.
We use the path-gradient estimator~\cite{Vaitl2022} to obtain stochastic
gradients of the loss.

We first train a base flow from scratch for the equal split $8\to4+4$
at $L=4$ and $\beta=2$. We then use its checkpoints to initialize
flows for other splits, lattice sizes, and couplings. The training
and transfer settings are given in the \EndMatterRef.
At $L=4$ and $\beta=2$, we test 25 ways of splitting lattices with
$N=8$, $16$, or $32$ time slices, keeping at least two time slices in
each segment. For each $N$, all splits use the same set of input gauge
configurations. We report the effective sample size (ESS), the
effective number of configurations after reweighting, as a percentage
of the number of input configurations.
For $M$ input configurations with weights $w_i=w_\theta(U_i)$, the
ESS fraction is $(\sum_{i=1}^{M} w_i)^2/(M\sum_{i=1}^{M}w_i^2)$.

\begin{figure}[htbp]
\centering
\includegraphics[width=\columnwidth]{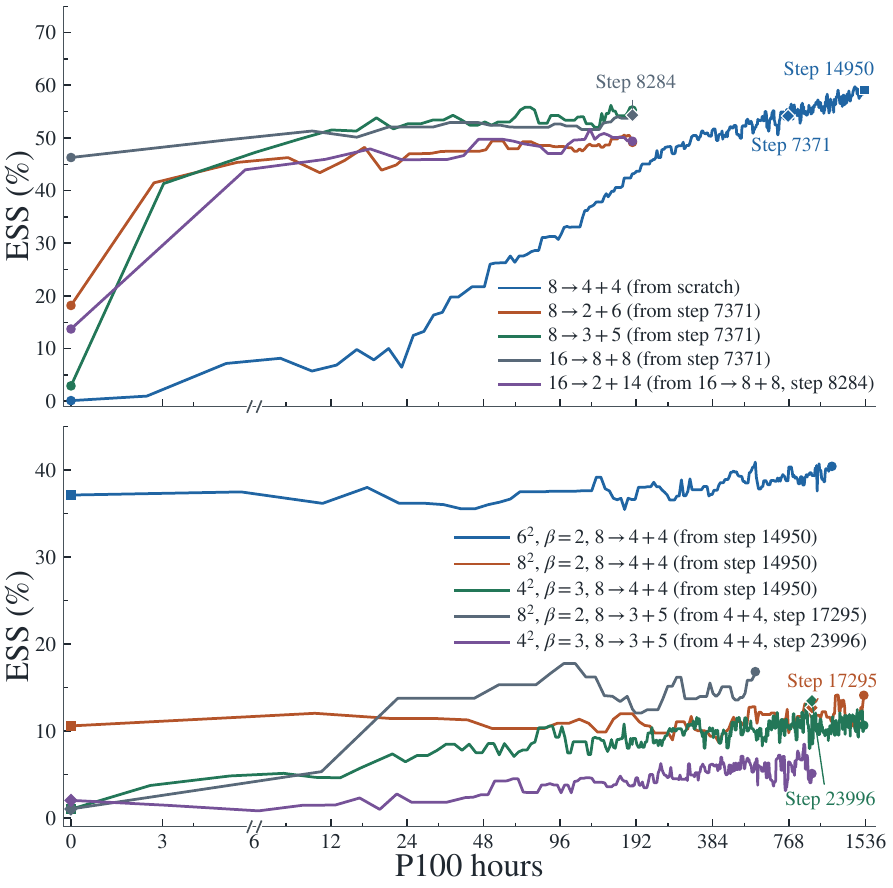}
\caption{\label{fig:training-transfer}Validation ESS during training.
The horizontal axis is linear up to 6 P100 GPU hours and logarithmic
(base 2) thereafter.}
\end{figure}

Figure~\ref{fig:training-transfer} shows the ESS during training on a
separate set of input configurations reserved for validation. The base
flow reaches $54\%$ after about 760 P100 GPU hours. Starting from this
checkpoint, the $8\to2+6$, $8\to3+5$, and $16\to8+8$ flows reach
$49\%$--$55\%$ after about 190 additional P100 GPU hours each. Transfer
thus achieves comparable ESS with substantially less training. Further
training also improves transfers to larger volumes and to $\beta=3$.
In a separate test, graph-based staple mixing increased validation ESS
by about $17\%$ at the same training step.

\begin{figure}[htbp]
\centering
\includegraphics[width=\columnwidth]{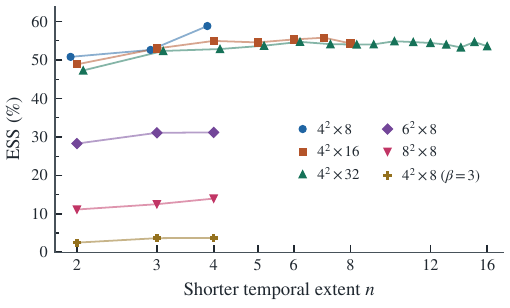}
\caption{\label{fig:ess}Final ESS versus the shorter temporal extent $n$.
The coupling is $\beta=2$ unless indicated otherwise. Some points are
shifted slightly along the horizontal axis for clarity.}
\end{figure}

Figure~\ref{fig:ess} shows the final ESS for all 34 splits on newly
generated configurations independent of training and validation. For
the 25 splits at $L=4$ and $\beta=2$, the ESS ranges from $47.3\%$ to
$58.9\%$ across $N=8$, $16$, and $32$. At $N=8$, the ESS decreases with
increasing $L$ at $\beta=2$ and with increasing $\beta$ at $L=4$. At
fixed spatial volume and coupling, a single trained flow can thus be
adapted to many temperature pairs while retaining high ESS.

\begin{figure}[htbp]
\centering
\includegraphics[width=\columnwidth]{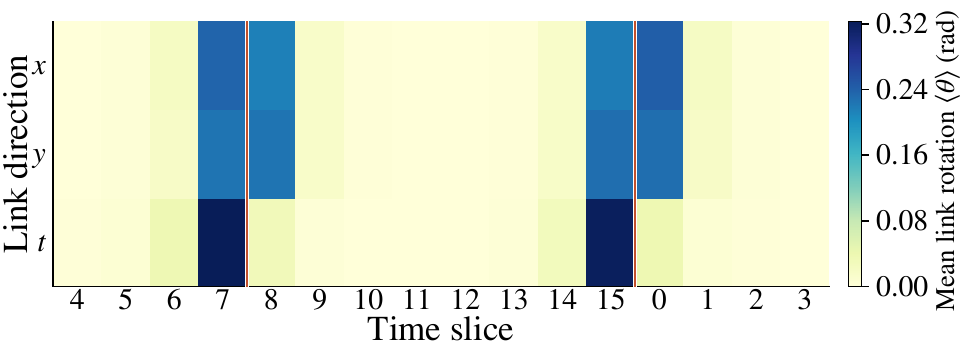}
\caption{\label{fig:link-rotation}Mean link rotation angle for the
$16\to8+8$ split at $L=4$ and $\beta=2$. Each cell averages over
spatial sites and 2048 input configurations. The horizontal axis gives
the starting time slice of each link, and the orange lines mark the
two cuts.}
\end{figure}

To visualize how the flow adapts the gauge field to the split geometry,
we compare the input value $U_\ell$ and the output value $V_\ell$ of
each link. We define the net rotation angle as
$\theta_\ell=\arccos\!\bigl(\tfrac12\operatorname{ReTr}[V_\ell U_\ell^\dagger]\bigr)$.
Under the common gauge transformations, the gauge rotations of $U_\ell$
and $V_\ell$ cancel inside the trace, so $\theta_\ell$ is gauge invariant.
For the $16\to8+8$ split shown in Fig.~\ref{fig:link-rotation}, the
temporal links crossing the cuts rotate by about $0.32$ rad on average.
The spatial links in the slices on either side of each cut also rotate
appreciably because they belong to the same temporal plaquettes changed
by the split. In the middle of each segment, the mean rotation angles
in all three link directions are below $2\times10^{-3}$ rad. Compared
with generating the split configurations from scratch using heatbath
sampling, the flow can therefore reuse most of the input configuration
and concentrate its adjustments near the cuts.

\textit{Finite-temperature signatures.---}
To demonstrate the finite-temperature signatures of the split lattices,
we calculate the partition-function ratio
\begin{equation}
 R_N(n)=\frac{Z(n)Z(N-n)}{Z(N)},
\end{equation}
where $Z(N_\tau)$ is the partition function of a periodic lattice with
$N_\tau$ time slices at the same spatial size and coupling. The input
and target probability densities are $p_s(U)=e^{-S_s(U)}/Z(N)$ and
$p_t(V)=e^{-S_t(V)}/[Z(n)Z(N-n)]$, respectively. Using
Eq.~\eqref{eq:transport-weight} and
$\rho_\theta(V)=p_s(U)/\mathcal J_\theta(U)$, we obtain
$\rho_\theta(V)w_\theta(U)=R_N(n)p_t(V)$. Integrating over $V$ gives
$R_N(n)=\langle w_\theta(U)\rangle_s$.

Physically, $\log R_N(n)$ is the dimensionless free energy of the
original lattice minus the sum of the dimensionless free energies of
the two split lattices. With $F(T)=-T\log Z$,
\begin{equation}
 \log R_N(n)=\frac{F(T_N)}{T_N}-\frac{F(T_n)}{T_n}
       - \frac{F(T_{N-n})}{T_{N-n}},
\end{equation}
where $T_N$ is the temperature of the original lattice, and $T_n$ and
$T_{N-n}$ are the temperatures of the two split lattices. All three
lattices have the same vacuum energy $E_0$. Its contribution to
$\log R_N(n)$ cancels exactly because $1/T_N=1/T_n+1/T_{N-n}$.
Shortening a segment raises its temperature and makes excited states
less suppressed. A departure of $\log R_N(n)$ from zero therefore
signals a thermal contribution above the vacuum.

Numerically, if the flow is perfect, the flowed density equals the
target density, $\rho_\theta(V)=p_t(V)$. Since
$w_\theta(U)=R_N(n)p_t(V)/\rho_\theta(V)$, every input configuration then
gives the same weight $R_N(n)$. The sample average therefore gives the
exact ratio with zero statistical error. This zero-variance limit is an
important advantage of using a flow to estimate partition-function ratios.
We compare the measurement efficiency of the flow with that of other
methods in the following section.

\begin{figure}[htbp]
\centering
\includegraphics[width=\columnwidth]{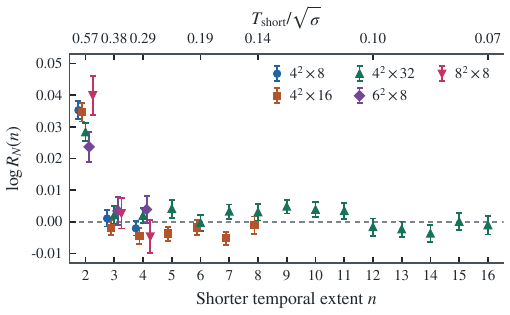}
\par\smallskip
\includegraphics[width=\columnwidth]{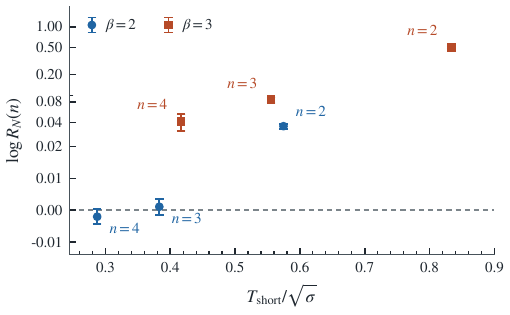}
\caption{\label{fig:partition-ratios}$\log R_N(n)$ for different temporal
splits. Temperatures refer to the shorter lattice and are converted
using $a\sqrt{\sigma}\simeq0.87$ at $\beta=2$ and $0.60$ at $\beta=3$.
Some points in the upper panel are shifted horizontally for clarity.
The vertical axis in the lower panel is linear near zero and
logarithmic farther from zero.}
\end{figure}

We use about 0.13, 0.20, and 0.26 million input configurations to
measure $\log R$ for the $L=4$ or $6$ cases at $\beta=2$, the $L=8$ case
at $\beta=2$, and the $\beta=3$ case, respectively.
The upper panel of Fig.~\ref{fig:partition-ratios} shows $\log R_N(n)$
at $\beta=2$ for different splits, original temporal extents, and
spatial volumes. At $n=2$, we observe a clear positive signal on all
the lattices shown. The values are comparable across $N=8$, $16$, and
$32$ at $L=4$ and show no clear trend with spatial volume at $N=8$.
For $n\ge3$, the results are consistent with zero within our statistical
precision. These results suggest that most of the thermal signal comes
from the shorter lattice.
The lower panel of Fig.~\ref{fig:partition-ratios} compares $\log R_N(n)$
at $\beta=2$ and $\beta=3$ on the same temperature axis, using original
lattices of size $4^2\times8$. At $\beta=3$, we see a positive signal for
all three splits, and $\log R$ increases as the shorter lattice gets
hotter. The smaller lattice spacing at $\beta=3$ lets the $n=2$ split
reach $T/\sqrt{\sigma}\simeq0.83$. At comparable temperatures, $\log R$
is larger at $\beta=3$ than at $\beta=2$. The smaller physical spatial
volume at $\beta=3$ may contribute to the difference.
Using flow reweighting, we measure $\log R$ precisely enough to see
it rise as the shorter lattice gets hotter, providing a clear
finite-temperature signature of the split lattices.

\begin{figure}[htbp]
\centering
\includegraphics[width=\columnwidth]{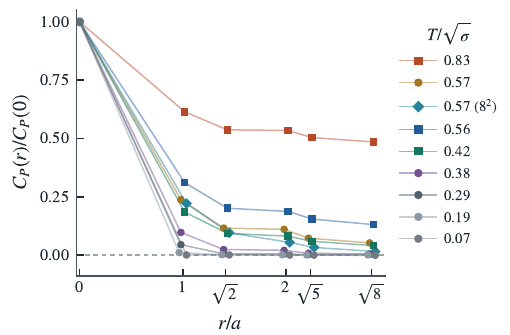}
\par\smallskip
\includegraphics[width=\columnwidth]{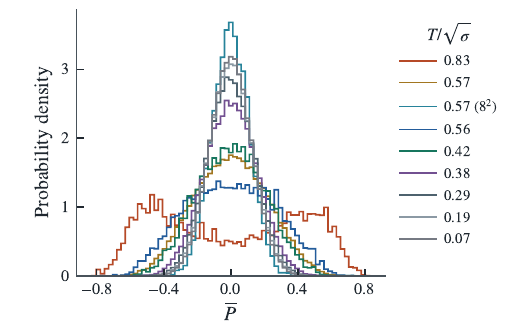}
\caption{\label{fig:polyakov-correlations}Normalized spatial Polyakov-loop
correlations (upper panel) and distributions of $\bar P$ (lower panel).
Points in the upper panel are slightly offset horizontally for clarity.}
\end{figure}

We also look for finite-temperature signatures in the spatial
correlations and distributions of Polyakov loops on the split lattices.
At each spatial site $\mathbf{x}$, the Polyakov loop is the normalized
trace of the product of temporal links around the periodic time direction,
$P(\mathbf{x})=\tfrac12\operatorname{ReTr}
\bigl[\prod_{t=0}^{N_\tau-1} U_t(\mathbf{x},t)\bigr]$.
The upper panel of Fig.~\ref{fig:polyakov-correlations} shows the spatial
correlation $C_P(r)=\langle P(\mathbf{x})P(\mathbf{x}+\mathbf{r})\rangle$
divided by its value at zero separation, $C_P(0)$. The correlations
generally decay more slowly at higher temperatures. At a continuous
phase transition, the correlation length diverges in the thermodynamic
limit, and the correlation decays as a power law at the critical
temperature~\cite{Caristo2022}. The slower decay we observe at higher
temperatures is consistent with the growth of the correlation length expected near
such a transition. As with $\log R$, we can interpret the difference
between the $4^2$ and $8^2$ lattices at $T/\sqrt{\sigma}\simeq0.57$ as
a finite-volume effect.

The lower panel of Fig.~\ref{fig:polyakov-correlations} shows the
distribution of the spatially averaged Polyakov loop,
$\bar P=L^{-2}\sum_{\mathbf{x}}P(\mathbf{x})$. The distribution is peaked
near zero at low temperatures, broadens as the temperature rises, and
develops two broad peaks on either side of zero at the highest
temperature. Together with the slower decay of the spatial correlations,
this change in the distribution supports the finite-temperature signal
seen in $\log R$.

\textit{Cost comparison for estimating $\log R$.---}
We first compare the costs of flow reweighting and the Bennett acceptance
ratio (BAR)~\cite{Bennett1976} for estimating $\log R$. BAR estimates
$\log R$ directly from two independent equilibrium ensembles generated
by heatbath, one on the original lattice and the other on the pair of
split lattices. For each configuration in either ensemble, we compute
the original-lattice action $S_s$, the split-lattice action $S_t$, and
their difference $\Delta S=S_t-S_s$. With the same number of
configurations in both ensembles, the BAR estimate $r=\log R$ is
obtained by solving
\begin{equation}
 \left\langle\frac{1}{1+e^{\Delta S+r}}\right\rangle_s
 =
 \left\langle\frac{1}{1+e^{-\Delta S-r}}\right\rangle_t ,
\end{equation}
where $\langle\cdot\rangle_s$ and $\langle\cdot\rangle_t$ are sample
averages over the original and split ensembles, respectively. Across
the 25 splits at $L=4$ and $\beta=2$, the standard errors of $\log R$
from BAR are about $188$--$1{,}079$ times as large as those from flow
reweighting.

We then compare the computational cost of the flow and nonequilibrium
Markov chain Monte Carlo (NE-MCMC)~\cite{Caselle2018} for estimating
$\log R$ with the same standard error. In NE-MCMC, we replace the flow
map with a sequence of heatbath sweeps while switching the action
linearly from $S_s$ to $S_t$. At $\beta=2$, we test several numbers of
switching steps for the $8\to2+6$ split at $L=4$ and $L=8$, and for the
$8\to4+4$ split at $L=8$. In each of the three cases, the lowest estimated
NE-MCMC cost among the switching lengths tested is about two to three
times the measured flow cost. The flow cost includes generating the input
configurations and measuring $\log R$ with an already trained model.

\textit{Conclusion and outlook.---}
We have proposed and demonstrated that temporal splitting can be used to
generate finite-temperature gauge samples from zero-temperature
configurations. Our gauge-equivariant flow uses a graph network to mix
staples from both geometries and focuses updates near the cuts. In
$2+1$-dimensional $\mathrm{SU}(2)$ gauge theory, the method lowers the
cost of estimating $\log R$, and both $\log R$ and Polyakov-loop
observables exhibit the expected thermal signatures.

With this approach, a high-statistics zero-temperature ensemble could
support a temperature scan at fixed lattice spacing, spreading the cost
of generating the input configurations across many temperature points.
This could change how finite-temperature lattice studies are designed by
making ensemble reuse a central part of the sampling strategy. Such a
scan could track how order parameters change across a deconfinement
transition. In particular, the partition-function ratios could be used
to determine the associated free-energy changes with high precision.
Larger networks may help extend the method to higher spacetime
dimensions and to $\mathrm{SU}(3)$ gauge theory.

\begin{acknowledgments}
\textit{Acknowledgments.---}
This work is supported by the National Natural Science Foundation of China under Grants No.~12575085, No.~12635009, and No.~12675103.
Numerical calculations were performed on the Xiangjiang-1 cluster at Hunan Normal University in Changsha and the Southern Nuclear Science Computing Center (SNSC).
\end{acknowledgments}

\bibliography{references}

\section*{End Matter}
\phantomsection
\label{sec:end-matter}

\textit{Details of the flow network.---}
On both the original and split geometries, we initialize four matrix
fields as $V_1^{(0)}=\cdots=V_4^{(0)}=\bar U$. For each link in each
field, we compute four staples, two in each transverse direction.
In each transverse direction, we add the two staples to obtain
$S_\nu=S_\nu^++S_\nu^-$. Following Ref.~\cite{Abbott2024}, we use
$S_\nu^\dagger$ and $VS_\nu V$ to update the intermediate fields $V$.
With $S_\nu^b$ denoting the staple sum from field $b$ in direction
$\nu$, and $\eta^{(1)}$ and $\eta^{(2)}$ denoting trainable
coefficients, the update before rescaling is
\begin{equation}
 \widehat V_a=V_a+\sum_{b=1}^{4}\sum_\nu
 \Big[\eta^{(1)}_{ab\nu}(S_\nu^b)^\dagger
 +\eta^{(2)}_{ab\nu}V_bS_\nu^bV_b\Big].
 \label{eq:staple-convolution-pass}
\end{equation}
We obtain the updated matrix by rescaling $\widehat V_a$ according
to its Frobenius norm,
\begin{equation}
 V'_a=\frac{\tanh q_a}{q_a}\widehat V_a,\qquad
 q_a=\sqrt{\|\widehat V_a\|_F^2+\epsilon_{\rm mach}},
\end{equation}
where $\epsilon_{\rm mach}$ denotes machine precision.
Applying this update once to every link gives the four fields
$V_1^{(1)},\ldots,V_4^{(1)}$. We repeat the procedure twice more,
recomputing the staples from the current fields and using a separate
set of trainable coefficients at each round, to obtain
$V_1^{(3)},\ldots,V_4^{(3)}$.
The convolution coefficients depend on the link direction and are
shared between the original and split geometries.

For each active link, we then compute the staple sums from these four
final fields,
\begin{equation}
 B_\nu^a=S_\nu^+(V_a^{(3)})+S_\nu^-(V_a^{(3)}).
 \label{eq:final-convolved-staples}
\end{equation}
The four fields and two transverse directions give eight staples per
geometry, and the two sets together give the sixteen matrices
$B_{\ell i}$ in Eq.~\eqref{eq:weighted-staple-mixing}. The index $i$
enumerates the geometry, field $a$, and transverse direction $\nu$.
The condition $\Omega(\mathbf{x},0)=\Omega(\mathbf{x},n)$ gives the
exchanged link destinations the same gauge rotation, so the staples
from the two geometries transform identically and can be mixed in
Eq.~\eqref{eq:weighted-staple-mixing}.

Following the residual-flow construction of Ref.~\cite{Abbott2024},
we form $P_{\ell i}=U_\ell\widetilde B_{\ell i}$ and construct
\begin{equation}
 G_\ell=\sum_i\alpha_i\Pi(P_{\ell i})
       +\sum_{ij}\gamma_{ij}\Pi(P_{\ell i}P_{\ell j}),
\end{equation}
where $\Pi$ takes the traceless anti-Hermitian part of a matrix.
The coefficients $\alpha_i$ and $\gamma_{ij}$ are trainable and shared
across the active links in each layer. The generator used in the link
update is $A_\ell=c_\ell G_\ell$, with real $c_\ell$.

\textit{Graph mixing.---}
The graph network computes the mixing coefficients $M_{\ell ij}$ in
Eq.~\eqref{eq:weighted-staple-mixing} using the original masked field
$\bar U$. Let $S_i(x)$, $i=1,\ldots,8$, denote the eight staples of
$\bar U$ at site $x$, four on the original geometry and four on the
split geometry. For each pair of staples, we compute
\begin{equation}
 Q_{ij}(x)=\frac12\operatorname{ReTr}\bigl[S_i(x)S_j^\dagger(x)\bigr].
\end{equation}
The endpoint rotations cancel inside the trace under $g$, so $Q_{ij}$
is gauge invariant. The input vector $f(x)$ contains the
upper-triangular entries of $Q$ and four additional binary entries.
The first is $1$ if the link at that site in the layer's update
direction is active and $0$ otherwise. Each of the remaining three
corresponds to one lattice direction and is $1$ if the split changes
the destination of the link in that direction and $0$ otherwise.
We first map $f(x)$ to a 64-component vector $h(x)$ using a trainable
affine map shared across sites and apply standard layer normalization
to obtain $z(x)=\operatorname{LN}(h(x))$. We denote by $m_s(x)$ and
$m_t(x)$ the averages of $z$ over the six forward and backward
neighbors of $x$ on the original and split geometries, respectively.
We then concatenate $z(x)$ with these two averages, map the result
back to 64 components, and add it to $h(x)$,
\begin{equation}
 u(x)=h(x)+A_{\rm mix}
 \begin{pmatrix}z(x)\\m_s(x)\\m_t(x)\end{pmatrix}
 +b_{\rm mix},
\end{equation}
with trainable $A_{\rm mix}$ and $b_{\rm mix}$. Next, we apply a
feed-forward update separately at each site,
\begin{equation}
 h'(x)=u(x)+F_2\!\left(\operatorname{SiLU}\!\left(
 F_1\!\left(\operatorname{LN}(u(x))\right)\right)\right),
\end{equation}
where $F_1$ and $F_2$ are trainable affine maps from 64 to 256 and from
256 to 64 components, respectively, and $\operatorname{SiLU}(v)
=v/(1+e^{-v})$ is applied componentwise. We repeat the neighbor mixing
and feed-forward update once, starting from $h'$ to obtain $h''$, and
use the resulting vector to compute
$o(x)=A_{\rm out}\operatorname{LN}(h''(x))+b_{\rm out}$
using a final trainable affine map. Finally, for an active link $\ell$
at site $x$, we arrange $o(x)$ as a $16\times16$ matrix $o_{ij}(x)$ and
set $M_{\ell ij}=o_{ij}(x)/\sqrt{16}$.

\textit{Training settings.---}
We focus the updates near the cuts through the choice of active links
and the geometric weights $d_\ell$ in Eq.~\eqref{eq:weighted-staple-mixing}.
The flow consists of 48 coupling layers arranged in four blocks of
12 layers each. In the first block, we update only the links in
plaquettes changed by the split and set $d_\ell=1$ for those links.
In each later block, we update all links, with larger values of $d_\ell$
near the cuts. To compute these weights, we use the graph Laplacians of
the two lattice geometries. On either geometry, the Laplacian $L$ acts
on a site field $\varphi$ as
\begin{equation}
 (L\varphi)(x)=\sum_{y\sim x}\bigl[\varphi(x)-\varphi(y)\bigr],
\end{equation}
where the sum runs over all nearest neighbors $y$ of $x$, with one
term for each gauge link connecting $x$ and $y$. We denote the
Laplacians on the original and split geometries by $L_s$ and $L_t$,
respectively, and use their average $L_{\rm av}=(L_s+L_t)/2$. We solve
$(I+L_{\rm av})h=s$, where $s(x)$ counts how many links in the changed
plaquettes meet site $x$ on the two geometries. This equation describes the steady
state of diffusion with damping. The source $s$ is concentrated near
the cuts, and diffusion spreads its effect to nearby sites, giving
a profile $h(x)$ that decreases away from the cuts. We rescale $h$
so that its maximum is one. For a link starting at $x$, let $y_s$ and
$y_t$ be its destinations on the original and split geometries,
respectively. We average the endpoint values of $h$ over the two
geometries to obtain the link weight
\begin{equation}
 d_\ell=\frac{2h(x)+h(y_s)+h(y_t)}{4}.
\end{equation}

The split produces two temporal segments of lengths $n_1=n$ and
$n_2=N-n$. Within segment $r=1,2$, we number the time slices by
$t_r=0,\ldots,n_r-1$. We assign each site with spatial coordinates
$(x_1,x_2)$ and local time $t_r$ a label $p_r\in\{0,1\}$, which we call
its phase,
\begin{equation}
 p_r=\bigl(x_1+x_2+t_r+
   \mathbf{1}_{\{n_r\ \mathrm{odd},\ t_r\ge(n_r+1)/2\}}\bigr)\bmod 2.
 \label{eq:odd-phase}
\end{equation}
For an odd-length segment, the extra term moves the pair of adjacent
sites with the same phase into the segment interior, so the links at
the cuts still connect sites with opposite phases. Each layer selects
one segment, one link direction, and one phase. Each block goes through
all $2\times3\times2=12$ possible combinations, one per layer. When
transferring the flow to a new lattice size or split, we recompute the
neighbors, active links, and geometric weights $d_\ell$ while keeping
the trainable parameters and optimizer state. We match the layers of
the old and new flows by block number, segment, link direction, and
phase.

We train the flow with Adam using 64 input gauge configurations per
optimization step. Before each step, we advance all 64 heatbath chains
by ten sweeps and take one configuration from each chain. We use complex
double precision and set the learning rates to $2.5\times10^{-4}$ for
the graph network and $10^{-3}$ for the remaining flow parameters.
We clip the gradient norm of each parameter group separately to a
maximum of one.

\end{document}